\documentclass{article}

\usepackage{arxiv}

\usepackage[utf8]{inputenc} % allow utf-8 input
\usepackage[T1]{fontenc}    % use 8-bit T1 fonts
\usepackage{hyperref}       % hyperlinks
\usepackage{url}            % simple URL typesetting
\usepackage{booktabs}       % professional-quality tables
\usepackage{amsfonts}       % blackboard math symbols
\usepackage{nicefrac}       % compact symbols for 1/2, etc.
\usepackage{microtype}      % microtypography
\usepackage{lipsum}		% Can be removed after putting your text content
\usepackage{graphicx}
\usepackage{natbib}
\usepackage{doi}

\usepackage{subcaption}
\usepackage{amsmath}
\usepackage{multirow}
\usepackage{placeins}
\usepackage{graphicx}

\newcommand{\orcid}[1]{%
  \href{https://orcid.org/#1}{%
    \includegraphics[height=1.6ex]{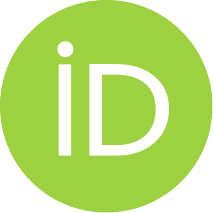}%
  }%
}

\title{Benchmark-oriented learning in an Algorithmic Information Theory course}

\author{%
\begin{minipage}{0.95\textwidth}
\centering
 Diogo Pratas\orcid{0000-0003-1176-552X}$^{1,2,3,4,*}$ and Armando J. Pinho\orcid{0000-0002-9164-0016}$^{1,2,3,*}$,
\end{minipage}
\\[0.5em]
{\small\begin{minipage}{\linewidth}\begin{center}
\begin{tabular}{ccc}
$^1$DETI - Department of Electronics, Telecommunications and Informatics,\\ University of Aveiro, 3810-193 Aveiro, Portugal \\
$^2$IEETA - Institute of Electronics and Informatics Engineering of Aveiro, and\\
$^3$LASI - Intelligent Systems Associate Laboratory, and \\
$^4$DoV - Department of Virology, University of Helsinki, 00014 Helsinki, Finland\\
$^*$Corresponding author: pratas@ua.pt\\
\end{tabular}
\end{center}\end{minipage}}
}

\date{}

\renewcommand{\shorttitle}{Benchmark-oriented learning in an Algorithmic Information Theory course}

\hypersetup{
pdftitle={The Raw Astronomical Image Compression Challenge},
pdfsubject={RAICC},
pdfauthor={André Ribeiro, Rúben Garrido, Violeta Ramos, António Alberto, Diogo Fernandes, João Varela, Eduardo Lopes, Rodrigo Abreu, Hugo Ribeiro, Tomás Brás, David Pelicano, Afonso Ferreira, Sebastião Teixeira, Maria Linhares, Martim Santos, Rui Machado, Duarte Santos, Gabriel Silva, Guilherme Rosa, João Roldão, Henrique Teixeira, Cláudia Seabra, Ricardo Fonseca, Richard Miranda, Hugo Castro, Ângela Ribeiro, Fouad Bellili, Luís Diogo, André Cardoso, Armando J. Pinho, Diogo Pratas},
pdfkeywords={Data Compression, Raw Astronomical Image Compression, Algorithmic Information Theory}}

\begin{document}
\maketitle

\begin{abstract}
Benchmarks are central to research in Computer Science, but their pedagogical use has received less attention than programming assignments, automated assessment, and project-based learning. This case study analyses benchmark-oriented learning in a master's-level Algorithmic Information Theory course, where 29 students in ten teams developed general-purpose lossless data compressors.
The assignment combined open-ended modelling, automated validation, public training data, hidden test data, resource constraints, a public leaderboard, and multi-objective evaluation. The evidence included the assignment design, team artefacts, benchmark results, and 117 valid compressor versions, together with explicitly identified invalid submissions. Versioned submissions revealed iterative technical development, while hidden evaluation distinguished instance-specific optimisation from transfer to related but unseen data. Multi-objective analysis also exposed trade-offs between compression effectiveness and execution time.
The results support benchmark-oriented learning as an authentic and iterative form of assessment that connects theoretical models with executable systems and makes generalisation and engineering trade-offs observable. However, the retrospective evidence does not establish causal learning gains or students' perceptions. The study therefore provides a bounded empirical analysis and design principles for replication.
\end{abstract}


\section{Introduction}

Computer Science students are often asked to produce programs that satisfy a functional specification. Such assignments are necessary, but they may incompletely represent the nature of advanced computational practice. Real systems are rarely evaluated on correctness alone. They must also satisfy constraints on memory, execution time, portability, robustness, reproducibility, maintainability, and output quality. These criteria interact, and improving one may degrade another. A compressor may, for example, reduce data size more aggressively through a more expressive probabilistic model, while becoming slower and more memory-intensive. A fast implementation may be operationally preferable even when it produces a larger output. Teaching students to reason about these trade-offs requires assessment models that make them observable.

Project- and problem-based learning have long been used in computing education to integrate technical knowledge in extended, open-ended assignments \citep{kay2000,szynkiewicz2026}. Authentic assessment similarly argues that students should perform tasks whose cognitive demands approximate disciplinary or professional practice, rather than merely reproduce declarative knowledge \citep{gulikers2004,ashfordrowe2014,roach2018}. Automated programming assessment adds speed and consistency, allowing students to test revisions at a frequency that would be impractical with exclusively manual assessment \citep{alamutka2005,ihantola2010,keuning2019,maguire2018}. These traditions provide important foundations, but they do not fully describe a teaching model organised around a benchmark with characteristics similar to those used in research, especially in the area of data compression.

Benchmarks occupy a particular position in computer science. They define common data, constraints, metrics, references, and execution protocols through which competing systems can be compared. In research, a benchmark operationalises claims that would otherwise be abstract: a method is faster, produces smaller outputs, is more accurate, more robust, or more general under particular conditions. When carefully transferred to the classroom, the same structure can convert theoretical ideas into observable computational behaviour. Students do not merely implement an algorithm. They formulate models, build complete systems, test assumptions, compare alternatives, interpret measurements, and defend why a solution occupies a particular position in a multi-objective design space.

This article analyses the \emph{2026 Algorithmic Information Theory Data Compression Challenge} as a pedagogical intervention. The associated technical study documented the benchmark, the submitted compressors, the reference systems, and the performance results \citep{ribeiro2026}. The present article asks a different question: what pedagogical function was performed by the benchmark design? The analysis focuses on the relationship between public development data and hidden evaluation data, repeated versioned submissions, explicit resource constraints, automated validation, comparative feedback, and multi-objective evaluation.

We use the expression \emph{benchmark-oriented learning} to describe a learning model with six interrelated properties: a complete computational artefact; a common and reproducible evaluation; repeated opportunities for revision; visible development data; withheld transfer data; and multiple criteria that prevent a single simplistic notion of success. The expression is intended to describe a pedagogical design model, not to claim that the use of benchmarks in teaching is novel.
Its distinguishing feature is that the benchmark itself structures the learning cycle, linking comparable artefacts, iterative measurement, withheld transfer cases, explicit resource constraints, and competing performance objectives.

The study makes four contributions. First, it relates benchmark-oriented learning to authentic assessment, project-based learning, automated feedback, and transfer. Second, it documents an implementation in an advanced elective Computer Science course using only confirmed information about the course and the benchmark. Third, it analyses team-level records and selected benchmark results to identify what the design made visible regarding iteration, specialisation, generalisation, and engineering trade-offs. Fourth, it derives principles and precautions for instructors wishing to use similar models in compression, machine learning, systems, information retrieval, security, compilers, databases, or other performance-oriented areas.

The evidence is intentionally bounded. For this retrospective study, no pre- and post-intervention conceptual inventory, comparison cohort, interviews, or individual analysis of grades were available. Consequently, the article does not claim that the intervention caused higher achievement, motivation, or retention. Instead, it analyses observable participation in the development process and the assessment possibilities created by the intervention.

\section{Conceptual framework}

\subsection{Authentic assessment and project-based learning in computing}

Authentic assessment concerns the degree to which an assessment approximates the cognitive activity, norms, context, and products characteristic of a relevant practice \citep{gulikers2004}. Authenticity is not equivalent to superficial realism. A task does not need to reproduce every detail of a business context to be pedagogically authentic; the central question is whether it requires students to make meaningful disciplinary decisions \citep{roach2018}. In Computer Science, such decisions include selecting representations, decomposing problems, designing algorithms, managing resources, validating correctness, evaluating alternatives, and communicating technical justifications.

The compressor project had strong cognitive authenticity. Students had to produce interoperable command-line programs that exactly reconstructed heterogeneous inputs and were evaluated under common resource and performance constraints. The open-ended modelling stage preserved student autonomy: teams could choose contexts, transformations, preprocessing, model mixtures, or file-type adaptations. At the same time, the common interface and benchmark made the solutions comparable. This balance between openness and constraint is important. A fully prescribed laboratory exercise may reduce design reasoning, whereas an unconstrained project may make assessment inconsistent and obscure the knowledge actually being assessed.

Project-based learning provides an additional framework. Extended computational projects allow students to coordinate individual and collective work, integrate concepts, and develop artefacts that exceed the scale of isolated exercises \citep{kay2000,szynkiewicz2026}. The benchmark project was carried out in small teams and concluded with a technical report and an oral presentation, in addition to the submission of executable binaries. Code was therefore not the only product: students also had to explain their modelling decisions and the results obtained through continuous in-class assessment. This combination supports constructive alignment between learning activities and outcomes associated with theoretical understanding, implementation, experimentation, and communication \citep{biggs2011}.

\subsection{Iteration, feedback, and automated assessment}

Feedback is most useful when it helps students understand current performance, intended performance, and the actions capable of reducing the gap between them \citep{hattie2007,nicol2006,shute2008}. Programming environments are particularly suited to rapid feedback because compilation, testing, resource measurement, and result comparison can be automated. Reviews of automated assessment show that these systems can support repeated practice at scale and produce consistent judgements, although their pedagogical value depends on what is measured and how feedback is presented \citep{alamutka2005,ihantola2010,keuning2019}.

The benchmark extended automated assessment beyond binary correctness. Each compressor was executed, its output was decompressed, the reconstruction was verified, and several performance measures were recorded. A team could therefore obtain evidence that a version was lossless but too slow; fast but ineffective at compression; highly compressive but specialised; or technically invalid. Versioned submissions transformed the project from a single final judgement into a development process. This structure approaches mastery-oriented practice, in that students can act on the evidence and resubmit, although the study did not measure whether each student reached predefined mastery thresholds \citep{bloom1968}.

A public leaderboard adds a dimension of social visibility to the challenge. It can make performance standards more concrete and stimulate iterative experimentation, but it can also focus attention excessively on relative position, disadvantage teams with slower initial progress, or turn formative feedback into a mechanism of social comparison. Research on competitive and cooperative gamification strategies in computing education suggests that students respond heterogeneously to public exposure of results and that the relationship between competition and cooperation should be deliberately designed rather than assumed to be universally motivating \citep{perez2026}. For this reason, leaderboard position should not be interpreted as a direct measure of learning, nor should it constitute the sole basis for assessment. In the model adopted, the course grade also included a theoretical examination and another practical assignment. In addition, participation in the challenge required the preparation of a concise report and an oral presentation, complementing the assessment of the experimental performance of the submitted programs.

To reduce the initial barrier to participation, the first submission consisted of a program based on a simple zero-order statistical model. This stage allowed all groups to quickly develop and submit a functional solution, establishing a common starting point from which they could introduce progressive improvements. The initial submission also provided instructors with an early opportunity to identify difficulties, ask continuous-assessment questions, and provide feedback specific to each team. An iterative cycle of benchmarking, result analysis, solution reformulation, and resubmission was thus initiated and accompanied the development of the assignment throughout the course.

\subsection{Hidden tests and transfer}

Visible tests are necessary during development, but they may encourage optimisation for known cases. This problem is not unique to students: overfitting to benchmarks is a general methodological problem in computer science. A system may achieve an excellent result by exploiting particularities of the evaluation data but fail to transfer to new instances. Transfer concerns whether knowledge or a method developed in one context remains useful when relevant characteristics of that context change \citep{barnett2002,bransford1999}.

Hidden tests operationalise a limited but relevant form of transfer. They do not measure all forms of conceptual transfer, and success on these tests does not prove deep understanding. Even so, they establish a more demanding criterion than repeated success on public examples. When public and hidden files represent related but distinct data regimes, the contrast can reveal whether a model captures general structure or a particular instance. In the present case, the public and hidden partitions included paired data classes, including protein data, data derived from source code, Wikipedia text, pseudorandom sequences, scientific numerical data, astronomical images, and binary files.

\subsection{Benchmark-oriented learning}

\begin{figure}[htbp]
    \centering
    \includegraphics[width=0.92\textwidth]{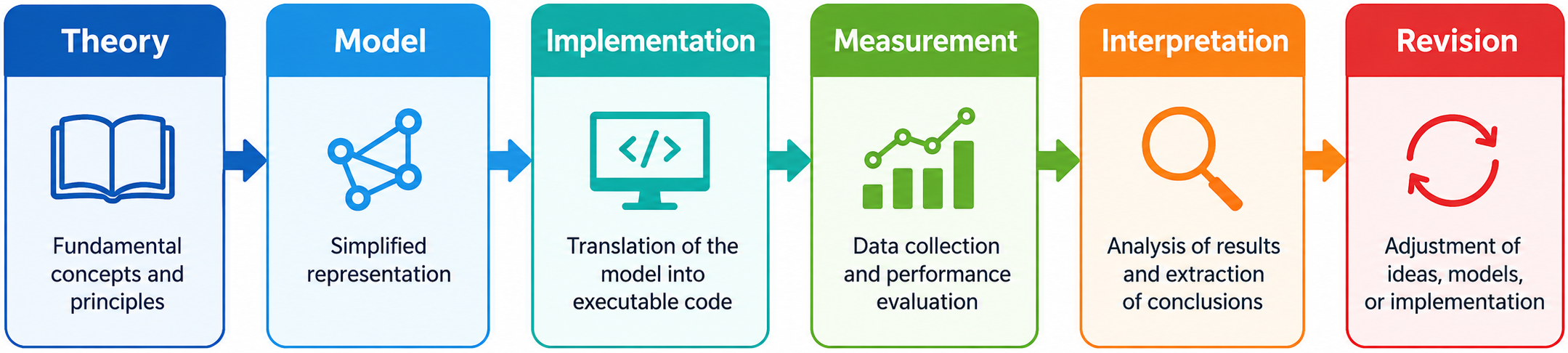}
    \caption{Benchmark-oriented learning cycle, in which theoretical concepts are converted into models, computationally implemented, evaluated through objective measurements, interpreted based on the results, and subsequently revised iteratively.}
    \label{fig:method}
\end{figure}

Based on these foundations, benchmark-oriented learning can be represented as a cycle, as described in Figure~\ref{fig:method}.

The benchmark provides the objective conditions for measurement, but its pedagogical value lies in the learning cycle around it. Public data and the automated assessment system allow frequent iteration of solutions, while hidden data assess the ability to generalise to cases not observed during development. Resource limits introduce realistic engineering constraints, and the use of multiple metrics requires students to make priorities explicit and analyse trade-offs among compression, execution time, memory consumption, and solution complexity. Teamwork makes it possible to address a sufficiently broad development task and promotes the distribution of responsibilities. In turn, the report, oral presentation, continuous in-class assessment, and feedback provided by instructors require students to explain the decisions made, interpret the results obtained, and articulate reasoning that cannot be inferred solely from the score achieved in the benchmark.

Table~\ref{tab:framework} relates the main design elements to their intended pedagogical functions and to the evidence available in this study. The distinction between intended function and available evidence is essential. For example, a leaderboard may aim to increase engagement, but the number of submissions alone does not reveal motivation. It demonstrates behavioural participation, not the psychological reason that explains it.

\begin{table}[!h]
\centering
\caption{Benchmark-oriented learning: design elements, intended pedagogical functions, and evidence available in the present study.}
\label{tab:framework}
\small
\begin{tabular}{p{0.22\textwidth} p{0.35\textwidth} p{0.34\textwidth}}
\toprule
\textbf{Design element} & \textbf{Intended pedagogical function} & \textbf{Available evidence} \\
\midrule
Complete lossless system & Integrate modelling, coding, interfaces, validation, and implementation & Valid and invalid executable results; technical descriptions of selected solutions \\
Public training data & Support experimentation, comparison, and revision & Versioned submissions and benchmark results on the training set \\
Hidden test data & Assess transfer to related but unseen instances & Differences in ranking and one documented case of dataset-specific optimisation \\
Resource constraints & Make memory and implementability part of correctness & Imposed limits of 8~GB of memory and 1~MB for the decompressor \\
Multiple metrics & Expose speed--compression trade-offs and reject a single notion of ``best'' & Compressed size, execution times, Weissman score, and Pareto frontiers \\
Leaderboard & Provide rapid comparative feedback and visible standards & Public benchmark results and repeated versions per team; absence of direct evidence on students' perceptions \\
Complementary team profiles & Distribute individual responsibility without eliminating technical interdependence & Solutions oriented towards speed, maximum compression, and balance between objectives \\
Regular in-person supervision & Provide formative feedback and make student reasoning observable & Instructor interaction with each team during practical classes \\
Responsible use of generative AI & Allow instrumental support without replacing understanding, intellectual authorship, and explainability & Oral questioning and one formative episode observed during development \\
Report and presentation & Require explanation, reflection, and technical communication & Course products\\
Collaborative scientific article & Require critical reading, revision, consolidation of results, and scientific communication & Scientific article made publicly available \\
\bottomrule
\end{tabular}
\end{table}

\section{Course context and intervention design}

\subsection{Course context and participants}

The intervention was implemented in the master's-level Algorithmic Information Theory course in the Department of Electronics, Telecommunications and Informatics at the University of Aveiro. The course combined theoretical and practical teaching each week, with approximately 1.5 hours allocated to each component. The content connected algorithmic information, data modelling, randomness, and lossless compression.

Twenty-nine students participated in the challenge, organised into ten small teams, mostly composed of three members. Course assessment included two practical group assignments, each accounting for 30\% of the final grade, and a theoretical examination accounting for the remaining 40\%. The benchmark analysed in this article constituted only one of those group assignments and therefore did not represent the entirety of course assessment. This distribution is pedagogically relevant because it reduced the risk that performance in a single activity or a single comparative ranking would disproportionately determine the student's overall achievement.

The unit of analysis in this article is the team and the compressor versions it submitted. Demographic variables, individual grades, private communications, and estimates of individual contribution were not analysed. The article therefore cannot analyse differential effects according to prior experience, gender, team role, or academic achievement.

\subsection{The compression task}

Each team designed and implemented a general-purpose, fully lossless compressor and its corresponding decompressor. The programs followed a common command-line interface, allowing the same evaluation system to execute all submissions. Students were required to use arithmetic coding or an equivalent range coder at the coding stage, while the modelling stage remained open. This separation was aligned with the course content: teams had to create software to estimate, transform, or automatically learn the structure of the source and then losslessly encode the probabilities associated with the symbols contained in the dataset. The distinction between modelling and coding, as well as the use of statistical models, contexts, reversible transformations, and arithmetic coding, corresponds to established principles of data compression presented to students in the theoretical part of the course \citep{sayood2018,salomon2007}.

A valid submission had to reconstruct all inputs exactly. In addition, maximum memory usage was limited to 8~GB (peak RAM), and the decompressor binary could not exceed 1~MB. The memory limit prevented solutions based on complete indexing without memory constraints, while the decompressor size limit discouraged the hidden inclusion of large data tables or complete input-specific information in the decoding executable. These requirements made implementability and fair comparison part of the assignment specification.

To promote both individual accountability and cooperation within teams, three complementary development profiles were defined: a compressor primarily oriented towards speed, a compressor oriented towards maximising compression, and a solution balanced between these two dimensions. Whenever team size allowed, each student assumed primary responsibility for developing and optimising one of these profiles. This distribution did not, however, correspond to three independent projects. The compressors shared components, models, transformations, data structures, and knowledge produced by the team, so a change introduced in one profile could be reused or adapted in the others. The design therefore sought to combine identifiable individual responsibility with technical interdependence, leading each student to deepen one engineering priority while simultaneously cooperating in the construction of a common base.

The practical assignment concluded with a concise technical report of no more than six pages and a 10-minute presentation, followed by 5 minutes of questions from the instructors. These products required teams to document the model, coding method, implementation choices, experiments, and interpretation of performance. The executable score could show what happened; the report, presentation, and argumentation/defence in response to questions were intended to explain why.

\subsection{Public training data and hidden test data}

The benchmark consisted of sixteen files, identified from A to P. Files A--H formed the public training partition, while files I--P constituted the hidden test partition. The public files were available for development and comparison on the leaderboard. The test files were withheld during the development period and used in the final evaluation.

The two partitions covered related but non-identical data regimes. Table~\ref{tab:data} describes the files. This pairing was central to the pedagogical design. A team could learn from a public protein, source-code, text, pseudorandom, numerical, image, or binary file, but the corresponding hidden case changed the source or the specific instance. The hidden data therefore assessed whether design decisions transferred beyond the exact public object.

\begin{table}[htbp]
\centering
\caption{Benchmark files. A--H were public during development; I--P remained hidden until the final evaluation.}
\label{tab:data}
\small
\begin{tabular}{c c p{0.67\textwidth}}
\toprule
\textbf{File} & \textbf{Partition} & \textbf{Description} \\
\midrule
A & Training & Protein sequence data from an \textit{Enterococcus} phage \\
B & Training & C source code \\
C & Training & English Wikipedia text \\
D & Training & Pseudorandom sequence \\
E & Training & CERN ATLAS floating-point numerical data \\
F & Training & Raw astronomical image data \\
G & Training & Raw astronomical image data \\
H & Training & Executable binary file (\texttt{zstd}) \\
\midrule
I & Test & Human protein sequence data \\
J & Test & Data derived from the \texttt{zlib} project source code \\
K & Test & English Wikipedia text distinct from file C \\
L & Test & Pseudorandom sequence generated with a different seed \\
M & Test & CERN ATLAS floating-point numerical data \\
N & Test & Raw astronomical image data \\
O & Test & Raw astronomical image data \\
P & Test & Binary package data (\texttt{deb}) \\
\bottomrule
\end{tabular}
\end{table}

\subsection{Automated assessment and feedback}

Automated execution of the submissions also required the instructors to build an isolated testing environment (\textit{sandbox}). Because the programs were submitted as executable binaries, implementation errors could cause unforeseen behaviour, including excessive memory consumption, non-terminating processes, improper creation or removal of files, and other failures capable of compromising the evaluation environment. Use of the \textit{sandbox} made it possible to impose resource limits, control execution time, and restrict access to the file system, reducing the risk that a faulty submission would affect the computer used by the instructor to perform the tests. This infrastructure made the evaluation process safer, more controlled, and more reproducible, while also adding a systems-engineering dimension to the design and implementation of the benchmark.

Using the \textit{sandbox}, the evaluation system compressed each file, decompressed the result, and compared the reconstruction with the original using a cryptographic hash function. A compression failure, decompression failure, missing output, or difference in the reconstruction produced an invalid result from the standpoint of losslessness. Compression and decompression commands were executed three times in the reported configuration, and the median wall-clock time was retained \citep{ribeiro2026}.

For compressor $c$ on a set of files $S$, the main size measure was the number of bits per original byte according to
\begin{equation}
\mathrm{b/B}_{c,S}=8\frac{C_{c,S}}{O_S},
\end{equation}
where $C_{c,S}$ represents the compressed size and $O_S$ the original size. Lower values indicate greater compression. Execution time was reported separately for compression and decompression and jointly as total time.

The leaderboard also presented a Weissman-type score relative to \texttt{gzip}:
\begin{equation}
W_{c,S}=\frac{R_{c,S}}{R_{g,S}}
\frac{\log(T^{\mathrm{total}}_{g,S}+1)}{\log(T^{\mathrm{total}}_{c,S}+1)},
\end{equation}
where $R$ represents the compression ratio, $T^{\mathrm{total}}$ corresponds to compression time plus decompression time, and the subscript $g$ identifies \texttt{gzip}. The measure rewards improvements in size and penalises execution time; it does not constitute a ranking based exclusively on compression.

From the beginning of the challenge, the instructors made available results obtained with representative state-of-the-art solutions described in the literature and with widely used reference compressors. These results established reference values for compression ratio and compression and decompression times, allowing students to assess the distance between their initial implementations and the performance of established solutions. Rather than interpreting the score obtained in isolation, teams could identify whether the main limitations lay in modelling effectiveness, computational efficiency, or the balance between the two. The presence of these references made the automated feedback more informative, defined concrete performance targets, and helped guide successive development and optimisation decisions.

Finally, Pareto frontiers were computed with respect to total execution time and bits per byte.
A compressor was considered non-dominated if no other valid compressor performed at least as well on both objectives and strictly better on at least one. This analysis avoided presenting the task as a race towards a single scalar score. A fast solution with moderate compression and a slow but highly compressive solution could both be technically defensible if they occupied non-dominated positions.

\subsection{In-person supervision, continuous assessment, and responsible use of AI}

Automated assessment was complemented by in-person supervision during practical classes. In each class, the instructors interacted at least once with each team, examining the state of the implementation, the changes made since the previous class, the results obtained, and the next steps. Teams were asked to explain the hypotheses underlying the modifications, the components of the compressors, the trade-offs between speed and compression, and the likely causes of the observed results. This regular contact made it possible to provide formative feedback, identify difficulties at an early stage, and assess aspects of understanding that could not be inferred from the binaries or leaderboard position. Importantly, the instructors also sought to ensure that all group members interacted.

Responsible use of generative artificial intelligence tools was permitted and encouraged as support for learning, namely to clarify concepts, explore alternatives, debug code, and review implementations. Students nevertheless remained responsible for understanding, adapting, and justifying any solution used, as assessed through continuous interaction and questioning during classes. In one formative episode, a team presented an apparently mature program but was initially unable to adequately explain its operation. After further study and instructor feedback, the team demonstrated substantially greater understanding and became more focused on explanation, experimentation, and its own development. The episode was not treated as evidence of improper AI use, but illustrates the importance of combining access to these tools with oral assessment, supervision, and explainability requirements.

\section{Research questions}

The study analysed three research questions that could be answered with the evidence available at team level:

\begin{description}
\item[Q1.] What evidence of iterative development is visible in the versioned benchmark submissions?
\item[Q2.] What did hidden testing reveal about specialisation to public data and transfer to related but unseen data?
\item[Q3.] How did multi-objective evaluation make different strategies and engineering trade-offs visible?
\end{description}

Questions concerning students' subjective experiences, individual conceptual change, causal effects on learning, or comparison with conventional assignments were excluded because the necessary data had not been collected.

\section{Method}

\subsection{Study design and data sources}

The study adopted a retrospective and descriptive case-study design. The bounded case corresponded to one implementation of the compression benchmark in a master's-level course. The intervention was not originally designed as a controlled educational experiment and, for that reason, the analysis prioritised transparent description and conservative inference.

Four data sources were used:

\begin{enumerate}
\item the design of the assignment and course, including the task, constraints, partitions, metrics, and products;
\item the structure of the versioned submissions, in which compressor names identified the team and version;
\item public benchmark records for 117 valid submitted versions, as well as invalid submissions identified by their respective validation status; and
\item the technical analysis of selected submission families, performance profiles, training and test behaviour, and binary similarity reported in the challenge article \citep{ribeiro2026}.
\end{enumerate}

A valid version is a technical artefact that completed the required protocol and reconstructed the evaluated data; it is not equivalent to an independent student, an independent experimental observation, or a learning gain. The total of 117 valid versions includes repeated development within submission families identified by team and should therefore be interpreted as evidence of the process, not as 117 independent observations. Invalid submissions were retained in the public record and marked as such but were excluded from performance comparisons. Their presence is pedagogically informative because it reveals debugging stages and reinforces that lossless validity preceded any optimisation of size or time.

\subsection{Analytical strategy}

Q1 was analysed descriptively through the number of submissions and the evidence concerning version families. The technical study reported that successive team versions involved changes in modelling strategy, context selection, parameter tuning, coding, and implementation. As an auxiliary measure of similarity between executables, we used the Normalized Compression Distance (NCD), a computable approximation of normalized information distance based on the lengths produced by a compressor \citep{cilibrasi2005}. Low NCD values within the same team were interpreted cautiously as evidence of technical continuity and incremental refinement. Because the measure depends on the compressor used and similarity between executables is also influenced by programming language, compiler, and build system, NCD was not treated as a direct measure of conceptual development.

Q2 was analysed by comparing the role of the public and hidden partitions and examining documented cases in which high performance on public data depended on instance-specific structure. No new generalisation index was calculated for the entire cohort because longitudinal training and test records suitable for such analysis were not available in the present dataset.

Q3 was analysed through the benchmark's Pareto and Weissman analyses and selected, confirmed examples of student-submission performance. The objective was not to present again the full technical ranking, available elsewhere \citep{ribeiro2026}, but to show what kinds of reasoning the assessment design made necessary.

\subsection{Data minimisation and ethical delimitation}

The analysis was restricted to technical artefacts aggregated at team level and benchmark results. Individual grades, demographic attributes, questionnaire responses, interview data, private messages, and personally identifiable behavioural records were not analysed. Student names are not associated with teams or results in this pedagogical analysis. The episode concerning AI use is presented in anonymised form as an illustrative pedagogical observation and was not part of a systematic analysis of student behaviour. Consequently, the study makes claims about pedagogical design and the observable technical process, not about individual students.

\section{Results}

\subsection{Q1: iterative development became visible in repeated technical artefacts}

The most direct evidence of sustained iteration is found in the submission record: the challenge generated 117 valid compressor versions, including repeated versions within development families identified by team. The public record also contained invalid submissions, explicitly marked as such, which were not included in performance comparisons. Together, these artefacts show a process in which teams alternated between implementation, fault detection, correction, and optimisation, rather than producing only one final solution in a single attempt. The cohort repeatedly produced executable artefacts that satisfied the common interface and losslessness checks.

Version identifiers preserved development lineages, such as \texttt{G1-V1}, \texttt{G1-V2}, and later versions. The technical documentation showed that revisions could involve changes in modelling strategy, contexts, parameters, preprocessing, entropy coding, and implementation. Selected submissions combined established components --- including context models, Burrows--Wheeler transforms, \emph{move-to-front} coding, run-length coding, differential coding, file classification, transform selection, and arithmetic or range coding --- in different sequences and combinations \citep{ribeiro2026}. The pedagogical task therefore did not consist only of reproducing an algorithm presented in class. It required teams to construct and revise a modelling pipeline.

Binary-similarity analysis using NCD provided supporting, although indirect, evidence. Several successive versions from the same team formed compact blocks of low distance, consistent with incremental development rather than complete replacement. This is the expected technical signature when a team maintains a functional code base and modifies selected components. The interpretation must remain limited: similar executables do not demonstrate better understanding, and different executables do not demonstrate deeper learning. Even so, together with the number of versions and the documented methodological changes, the pattern confirms that the benchmark captured a process of repeated engineering revision, rather than only final products.

The automated protocol was important to this process. Each valid iteration had to compile or execute correctly, compress the data, decompress them, and reconstruct the input exactly. A change that improved compression but broke reversibility did not constitute an improvement under the definition of the task. Assessment therefore kept correctness linked to optimisation.

\subsection{Q2: hidden testing distinguished exploitation of public data from transferable modelling}

The training--test split created a practical test of whether a technique captured class-level structure or instance-level details. The clearest example involved the paired pseudorandom files D and L. One submitted compressor, \texttt{G7-V10}, identified that public file D had been generated by a linear congruential generator and exploited its parameters to represent the file extremely compactly. This result constituted an intellectually strong act of reverse engineering and model discovery. On the public file, it transformed apparent randomness into a short algorithmic description.

However, hidden file L was generated with a different seed, and the same specialised strategy did not transfer. The case is pedagogically valuable precisely because it does not allow a simplistic classification as success or failure. The solution demonstrated excellent analysis of the visible object, but the corresponding hidden file showed that the resulting compressor was not equally robust across instances. Students could therefore observe a central distinction in both Algorithmic Information Theory and empirical computer science: discovering a concise description of a sequence is not the same as constructing a general model of a class of sources.

The complete benchmark showed that the exact set of Pareto-optimal solutions changed between training and test. The general pattern of speed and compression remained, but some methods changed relative position when the data changed. This result made generalisation visible without claiming that hidden tests were a perfect measure of understanding. The hidden partition remained finite and designed by the instructors; a team could generalise to those eight files and fail on others. Its pedagogical value lay in introducing a consequential change of instance after the development decisions had been made.

The paired design was stronger than a hidden set unrelated to the public data. The pairs A/I, B/J, C/K, D/L, E/M, F/N, G/O, and H/P shared general data classes but differed in source or instance. This allowed a more interpretable question: did a model developed from a protein, text, source-code, numerical, image, pseudorandom, or binary case remain useful on another case? The answer could vary across file types and algorithms, which is itself an important lesson about inductive bias.

\subsection{Q3: multi-objective evaluation exposed qualitatively distinct strategies}

The performance results did not support a single total ordering of technical quality. This diversity was partly anticipated in the assignment design itself, since teams had been encouraged to develop distinct profiles oriented towards speed, maximum compression, and a balance between the two objectives. Multi-objective evaluation therefore allowed comparison not only among different teams but also among complementary strategies developed within the same team. The fastest compressors generally produced larger outputs, while stronger modelling reduced size at the cost of greater computational expense. The Pareto representation made this structure explicit by identifying non-dominated solutions rather than declaring a universal winner.

Table~\ref{tab:selected} presents three confirmed examples of team-identified submissions in the overall benchmark. The examples are illustrative rather than exhaustive. \texttt{G7-V8} was extremely fast and achieved the highest Weissman score among the team-identified submissions present in the upper ranking. \texttt{G7-V10} produced a much smaller representation with a higher but still moderate total time; its result was partly driven by the specialised strategy for the pseudorandom file discussed earlier. \texttt{G1-V25} achieved a similarly small size but required considerably more time. These solutions are not interchangeable. Each expresses a distinct engineering priority.

\begin{table}[htbp]
\centering
\caption{Illustrative results in the overall benchmark for three team-identified submissions. Values are reproduced from the technical benchmark record. Lower b/B and total time values are better; the Weissman score rewards a balance between speed and compression relative to \texttt{gzip}.}
\label{tab:selected}
\small
\begin{tabular}{l r r r p{0.30\textwidth}}
\toprule
\textbf{Submission} & \textbf{b/B} & \textbf{Total time (s)} & \textbf{Weissman} & \textbf{Visible strategic profile} \\
\midrule
\texttt{G7-V8} & 6.467 & 0.13 & 7.057 & Very high speed, with more modest compression \\
\texttt{G7-V10} & 4.557 & 14.88 & 0.442 & Strong size reduction; includes dataset-specific generator reconstruction \\
\texttt{G1-V25} & 4.585 & 238.42 & 0.222 & Strong size reduction through substantially higher computational cost \\
\bottomrule
\end{tabular}
\end{table}

The assessment design required students to interpret why a solution achieved a good result. A high Weissman score could favour a fast implementation with moderate compression. A low b/B result could favour a much slower model. A position on the Pareto frontier could result from general strength or exceptional performance on a single file. These distinctions prevented the leaderboard from functioning as a simple substitute for competence. A position was the starting point of analysis, not the conclusion.

\subsection{Algorithmic diversity and engineering practice}

The submitted systems used varied combinations of statistical models, transformations, file-type detection, preprocessing, and coding strategies. This diversity is pedagogically relevant because the benchmark did not have a single expected implementation. Teams could reach competitive regions of the design space through different paths.

Resource limits also changed what counted as a legitimate solution. Exact reconstruction alone was insufficient. The compressor had to operate within the memory limit, and the decompressor had to remain compact. The requirement for a complete decoder is especially important in compression education: a model capable of describing how to encode data but unable to support deterministic reconstruction does not constitute a lossless compression system. Students therefore had to manage metadata, transformation reversibility, numerical consistency, and interface compatibility.

The common Linux execution environment and command-line protocol shifted attention even further from classroom pseudocode to implementable artefacts. Adaptation scripts could adjust implementations to the interface, but the evaluation procedure remained identical. This reproducibility supported fair comparison and created a public technical record that could be inspected beyond the course.

\subsection{What the evidence does not demonstrate}

The results establish that the design generated repeated valid artefacts, also recorded invalid attempts, exposed a concrete contrast between specialisation and generalisation, and made multiple engineering objectives visible. They do not demonstrate why teams submitted repeatedly, whether all members contributed equally, whether students felt motivated or discouraged by the leaderboard, whether conceptual understanding improved, or whether the approach outperformed a conventional project. The episode concerning AI shows one possible pedagogical intervention, but it does not allow the frequency, forms, or effects of the use of these tools in the cohort to be estimated.

Likewise, technical excellence is not equivalent to learning. A team with substantial prior experience in compression could produce a strong compressor with limited new learning; another team could learn substantially and remain in a lower position. The absence of individual baseline data prevents these cases from being distinguished. These limitations guide the following discussion.

\section{Discussion}

\subsection{From abstract information theory to executable models}

The benchmark made central ideas of Algorithmic Information Theory operational. Students had to identify regularities in data, represent them through statistical models or reversible transformations, encode the remaining information, and ensure exact reconstruction. The pseudorandom-file example illustrates this connection particularly well: a sequence that appears incompressible under a generic model can become highly compressible once its generating mechanism is identified.

This alignment was a central feature of benchmark-oriented learning. The executable artefact directly reflected the students' model of the information source, while the evaluation procedure required the same forms of reasoning addressed in the course. The task also reproduced practices common in compression research, including comparison on shared datasets, exact reconstruction, resource measurement, and analysis of performance trade-offs.

\subsection{Hidden tests and limited transfer}

Hidden tests extended the role of automated assessment beyond preventing hard-coded solutions. Because the hidden files were paired by data class with the public files, they provided a limited test of whether modelling decisions transferred to related but unseen instances.

The D/L pseudorandom pair illustrates this distinction. Reconstructing the generator of the public file was a strong instance-specific result, but the strategy did not transfer when the hidden file used a different seed. The pedagogical value lies in distinguishing between finding a concise description of one object and constructing a robust model of a class of sources.

Future implementations should explicitly require students to analyse the hidden-test results after their release, identifying which assumptions transferred, which failed, and how the method should be revised. This would extend the benchmark into a second feedback cycle rather than treating hidden evaluation only as a final score.

\subsection{Iteration, feedback, and the leaderboard}

The 117 valid submitted versions, together with explicitly marked invalid attempts and repeated versions within team development families, provide evidence of sustained technical iteration. However, the number of submissions should not be interpreted as a direct measure of learning. Repeated submissions may represent productive experimentation, debugging, parameter tuning, or trial-and-error search.

The leaderboard supported rapid comparative feedback, but it was only one component of the pedagogical design. Public rankings can encourage experimentation, but may also promote excessive optimisation for visible cases or social comparison. Three features reduced these risks: multiple performance criteria, hidden evaluation data, and complementary assessment through theoretical, written, oral, and continuous in-class components.

A useful extension would be a lightweight experiment log in which each submission records the hypothesis, modification, expected effect, observed effect, and subsequent decision. Such records would make the reasoning underlying iteration more visible and provide stronger evidence than executable versions alone.

\subsection{Explainability, AI, and instructor supervision}

Automated evaluation can establish correctness and performance, but it cannot determine whether students understand the submitted solution. Regular interaction with each team therefore remained important for examining modelling assumptions, implementation decisions, reversibility, and engineering trade-offs.

This requirement becomes particularly relevant when generative AI tools are permitted. Students were allowed to use such tools for clarification, debugging, and exploration, but remained responsible for understanding, adapting, verifying, and defending their solutions. The observed episode in which a team initially presented a mature program without being able to adequately explain it illustrates the diagnostic value of oral questioning and continuous supervision. The episode should not be generalised to the cohort, but it supports including explainability and technical defence as explicit assessment requirements.

\subsection{Multi-objective evaluation and engineering judgement}

Compression quality could not be reduced to a single objective. Faster compressors generally produced larger outputs, whereas stronger modelling often improved compression at greater computational cost. Pareto analysis made these alternatives explicit by identifying non-dominated solutions rather than imposing a universal ranking.

The Weissman score provided an additional scalar perspective, but any combined score necessarily embeds assumptions about the relative importance of compression and execution time. Presenting separate metrics together with Pareto relationships therefore encouraged students to interpret performance in context.

This principle extends beyond compression. Machine-learning, database, security, and other systems-oriented assignments can similarly expose trade-offs among predictive quality, latency, memory, robustness, storage, or other relevant objectives. Benchmark-oriented learning is most useful when students must justify the region of the design space that their solution is intended to serve.

\section{Design principles for replication}

The case suggests a set of practical principles for implementing benchmark-oriented learning. As described in Table~\ref{tab:design-principles}, these principles are derived from the observed intervention and should not be interpreted as evidence of comparative pedagogical superiority.

\begin{table}[ht]
\centering
\caption{Design principles for benchmark-oriented learning.}
\label{tab:design-principles}
\begin{tabular}{p{0.32\linewidth} p{0.62\linewidth}}
\hline
\textbf{Principle} & \textbf{Implementation guidance} \\
\hline
Align with disciplinary knowledge &
Require students to operationalise core course concepts through the benchmark artefact. \\

Preserve openness with constraints &
Standardise interfaces, correctness, and resources while leaving meaningful modelling and algorithmic decisions open. \\

Pair public and hidden data &
Use related but distinct cases so that specialisation and transfer can be interpreted. \\

Validate before optimising &
Verify execution and exact correctness before considering performance. \\

Use multiple objectives &
Report separate metrics and Pareto relationships rather than relying exclusively on a composite score. \\

Support structured revision &
Allow versioned submissions and record hypotheses, changes, results, and subsequent decisions. \\

Combine automated and dialogic feedback &
Complement benchmark measurements with instructor interaction and explanation of technical decisions. \\

Require explainability &
When AI or other support tools are allowed, require understanding, verification, adaptation, and oral defence. \\

Separate feedback from grading &
Use benchmark performance alongside reasoning, robustness, reports, and presentations. \\

Analyse hidden results &
Require students to examine which assumptions transferred and how their methods could be improved. \\

Protect students and reproducibility &
Use team identifiers rather than individual rankings, and release shareable data, scripts, metrics, and environment details. \\
\hline
\end{tabular}
\end{table}

A minimal implementation does not require a large competition infrastructure. One public case, one related hidden case, automated correctness checking, two performance objectives, and opportunities for revision may already reproduce the essential learning cycle. The central requirement is that measurement, interpretation, and revision remain connected to the disciplinary knowledge being assessed.

\section{Limitations and threats to validity}

\subsection{Construct and internal validity}

The available evidence primarily describes technical behaviour. Submission counts indicate iteration, not learning or motivation; binary similarity indicates technical continuity, not conceptual development; and benchmark performance measures compressor behaviour on the selected files rather than general computational competence.

The hidden partition also represented only a limited form of transfer. It contained eight instructor-selected files, and success or failure on those cases cannot establish general transfer beyond the benchmark.

The study had no control condition, randomisation, baseline assessment, or pre- and post-intervention measurement. It therefore cannot attribute observed outcomes to individual components such as the leaderboard, hidden tests, team structure, instructor feedback, or prior knowledge. Team-level data also prevent reliable analysis of individual contribution or conceptual change.

\subsection{External validity}

The case involved 29 master's-level students with sufficient programming experience to develop complete compression systems. The observed development patterns may therefore not generalise directly to introductory courses, larger cohorts, online teaching, or domains in which automated performance evaluation is less practical. The proposed design principles should be interpreted as analytically transferable recommendations rather than population-level findings.

\subsection{Retrospective design and researcher positionality}

The instructors designed the course and benchmark and are also the authors of this study. Their detailed knowledge of the intervention supports accurate description but may favour positive interpretations. In addition, the retrospective design meant that questionnaires, interviews, conceptual inventories, contribution records, and systematic experiment logs were not collected prospectively.

To limit overinterpretation, the analysis distinguishes technical observations from pedagogical inference, includes negative or ambiguous results such as dataset-specific optimisation, and does not infer motivation or causal learning effects from submission behaviour.

The public benchmark retained both valid and invalid submissions, but informal experiments, failure diagnoses, requests for assistance, and students' reasoning were not recorded with equivalent detail. The study therefore captures the visible technical trajectory rather than the complete learning process. A prospective replication should combine benchmark records with structured experiment logs, post-task reflection, and appropriate student-level evidence under an approved ethical protocol.

\section{Implications for future research}

A more robust evaluation of benchmark-oriented learning should be designed prospectively. First, conceptual measures should distinguish theoretical understanding of modelling and coding from implementation performance. Second, submission logs should include hypotheses and categories of change, allowing productive experimentation to be separated from blind search. Third, students should be surveyed or interviewed about competition, collaboration, feedback, workload, hidden tests, and the use of AI tools. Fourth, individual contribution and team processes should be analysed without compromising psychological safety. Fifth, a comparison between cohorts or assignment models could test whether paired hidden data and multi-objective feedback alter transfer, strategy diversity, or retention.

A particularly useful design would compare three feedback conditions: automated correctness-only assessment; public performance feedback with a single scalar metric; and benchmark-oriented feedback with paired hidden tests and Pareto analysis. Outcomes could include conceptual transfer, quality of experiment logs, diversity of models, final technical validity, and student perceptions. A study of this kind would go beyond the descriptive evidence available here and make it possible to test which benchmark components add pedagogical value.

Research should also examine equity. Public rankings may interact with prior experience and self-confidence, and team projects may conceal unequal participation. The same feature that motivates one student may discourage another. Mixed-method evidence is therefore needed before general claims about engagement can be made.

\section{Conclusion}

This case study analysed a research-style data compression benchmark as a pedagogical model in a master's-level Algorithmic Information Theory course. Twenty-nine students in ten teams produced 117 valid compressor versions under common technical constraints. Public data supported iterative development, hidden paired data exposed limits of instance-specific optimisation, and multi-objective evaluation revealed speed--compression trade-offs.

The results suggest that benchmark-oriented learning can provide an authentic and reproducible environment linking theory, implementation, generalisation, and engineering judgement. Automated assessment was complemented by supervision and requirements for explainability, particularly when AI tools were used. However, the available evidence does not demonstrate superior learning compared with other pedagogical approaches.

The main lesson is not simply to add a leaderboard, but to build a coherent assessment system combining correctness, revision, public and hidden data, multiple objectives, and written and oral interpretation. In this form, a benchmark can serve both as a competition and as an instrument of disciplinary learning.

\section*{Data availability statement}

The benchmark resources, leaderboard data, including the valid or invalid status of submissions, submitted binaries, and source code of selected implementations are available at \url{https://aitdcc.github.io/}. The technical benchmark report is available in \citet{ribeiro2026}. This pedagogical article does not release individual grades, personal data, or private student communications.

\end{document}